\documentclass[conference]{IEEEtran}

\usepackage{soul, xcolor}

\IEEEoverridecommandlockouts
\usepackage{amsmath,amssymb,amsfonts}
\usepackage{algorithmic}
\usepackage{graphicx}
\usepackage{textcomp}
\usepackage{xcolor}
\usepackage{float}
\usepackage[bookmarks=false]{hyperref}
\usepackage[
  backend=biber,
  style=ieee,
  citestyle=numeric-comp,
  sorting=none
]{biblatex}
\usepackage{mathtools}
\usepackage{cleveref}
\usepackage[english]{babel}
\usepackage{amsthm}
\usepackage{tikz}
\usepackage{tkz-euclide}
\usepackage{booktabs}

\def\BibTeX{{\rm B\kern-.05em{\sc i\kern-.025em b}\kern-.08em
    T\kern-.1667em\lower.7ex\hbox{E}\kern-.125emX}}

\usepackage{tikz}
\usepackage{pifont}
\usetikzlibrary{arrows.meta,patterns,positioning,shapes.geometric}

\begin{document}

\title{Repeater-Assisted Sensing via Optimized Distributed Illumination
\thanks{This work was supported in part by the Excellence Center at Linköping-Lund in Information Technology (ELLIIT), in part by the Knut and Alice Wallenberg (KAW) foundation, and in part by the Swedish Research Council (VR).}
}

\author{\IEEEauthorblockN{Henrik Åkesson, Diana P. M. Osorio, Erik G. Larsson}
\IEEEauthorblockA{\textit{Communication Systems}, \textit{Linköping University}, Linköping, Sweden \\
Emails: \{henrik.akesson, diana.moya.osorio, erik.g.larsson\}@liu.se}
}

\maketitle

\begin{abstract}
Network-controlled repeaters have recently been envisioned as low-cost network components capable of mitigating coverage holes and enhancing channel rank. Despite their potential to extend sensing coverage when direct illumination of the target is blocked, their role in sensing remains largely unexplored. In this paper, we investigate a repeater-assisted bistatic sensing system in which a swarm of jointly controlled, mutually interacting repeaters provides an indirect propagation path between a transmitting access point (AP) and a blocked target. We formulate the received sensing SNR at a receiving AP while accounting for amplified noise and clutter, repeater and AP power constraints, and stability concerns in the repeater swarm. A joint optimization of the transmit precoder and the complex repeater gains is proposed to maximize sensing SNR. Different topologies for the repeater swarm are investigated and target detection capabilities are shown for both a uniform linear array deployment and a circular deployment. Results demonstrate improved target detection compared to fixed-gain repeater operation for both topologies, but the circular deployment performs better overall. 
\end{abstract}


\section{Introduction}
Radio-frequency sensing is widely used for high-precision detection, localization, and tracking. The use of multiple-input multiple-output (MIMO) and phased-array radar can further enhance sensing performance by providing increased spatial resolution and additional spatial degrees of freedom \cite{talisa_benefits_2016}. Still, some physical limitations remain challenging even for MIMO radar, such as physical blockage of the radar target. Under blockages, sensing can be supported by new network components. Two commonly discussed network components are reconfigurable intelligent surfaces (RIS), and network-controlled repeaters \cite{ayoubi_network-controlled_2023,bjornson_intelligent_2020,abedini_smart_2024}.

In integrated sensing and communications (ISAC) networks, RIS-aided sensing has been widely investigated \cite{li_ris-based_2025}, whereas repeaters have received considerably less attention in the literature. Also, repeaters have shown performance improvements in communication-centric systems, potentially approaching the performance of distributed MIMO \cite{willhammar_achieving_2025}. Herein, we focus on their potential for sensing and ISAC systems.

Recently, the potential benefits of repeaters for sensing have been reported. In \cite{werbunat_multichannel_2024}, multi-channel repeaters are shown to effectively enlarge the virtual aperture to enhance direction-of-arrival estimation and angular resolution. For swarm repeaters, \cite{jopanya_enabling_2025} demonstrates their potential for drone detection and shows how the repeater gains can be jointly optimized to improve echoes of weak targets in a MIMO-ISAC system. Reference \cite{chowdhury_performance_2026} demonstrates how dual-antenna repeaters can be utilized effectively in a bistatic ISAC scenario with simultaneous data transmission and target detection. The authors develop a generalized likelihood ratio test framework and also account for the detrimental effects of amplified interference.

\subsection{Problem Formulation}
In \cite{osorio_physical-layer_2026}, the role of repeaters in ISAC and their practical considerations are discussed, with the deployment and control of a repeater swarm identified as an important open problem. Motivated by this, we consider the following research question: How should a swarm of repeaters be deployed to maximize target illumination for sensing? To isolate the contribution of the repeaters, we consider a scenario in which the direct link between the transmitting access point (AP) and the target is completely blocked, i.e. non-line-of-sight (NLOS), while the repeaters have line-of-sight (LOS) links to both the transmitting AP and the target. Addressing the deployment problem first requires a model that captures the interactions within a general repeater swarm and their effect on target illumination. Moreover, coupling between the repeaters gives rise to an inherent stability constraint that must be accounted for in the system design \cite{bai_repeater_2026}.

\subsection{Contributions}
The contributions of this paper include an optimization problem for maximizing the SNR of a repeater-assisted bi-static sensing system with LOS blockage between the transmitting AP and the sensing target. Moreover, a comparison between two topologies: a uniform linear array (ULA) repeater swarm deployment, and a circular deployment, is carried out to provide insights into the effect of topology on sensing performance.

\section{System Model}
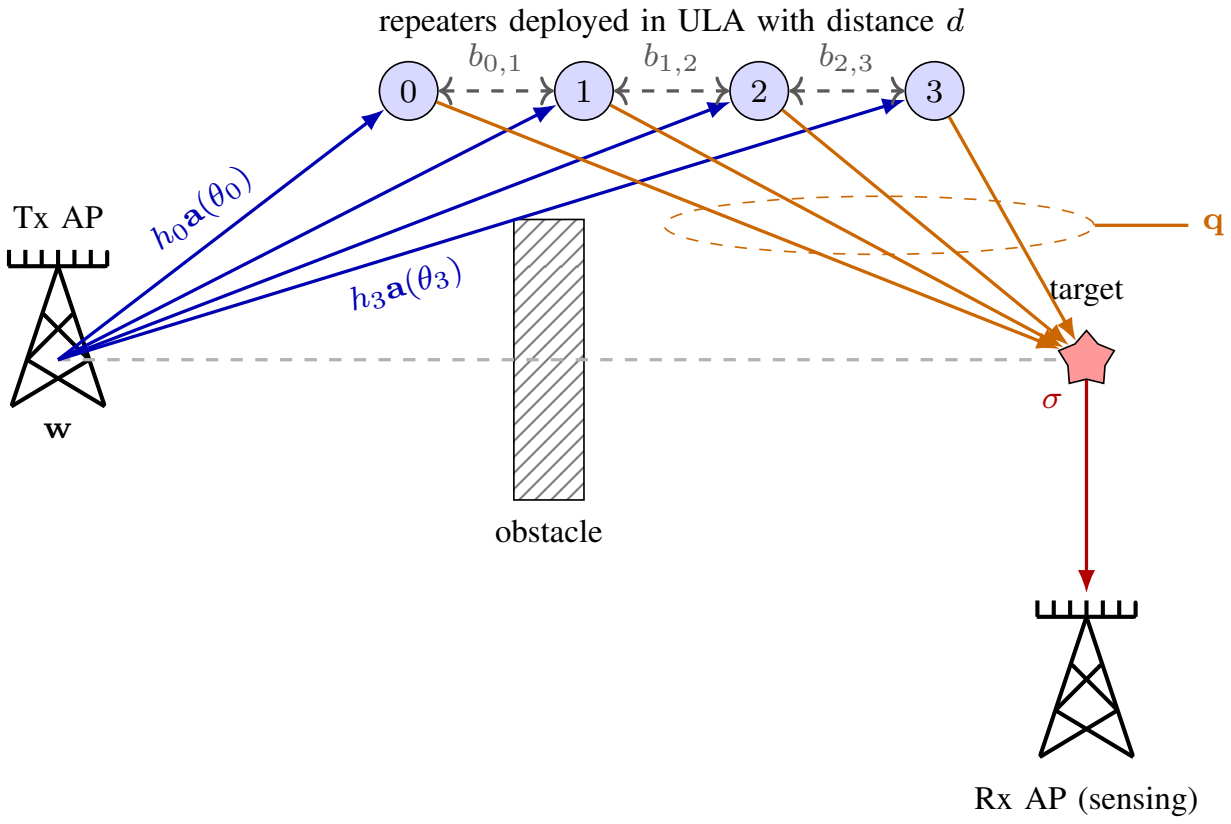
\begin{figure}[t]
    \centering
    \resizebox{\columnwidth}{!}{\usetikzlibrary{calc,fit,positioning,shapes.geometric,arrows.meta,patterns}
\tikzset{
	bs/.pic = {                                      
		\draw[line width = 1pt,-round cap] (0,0.4\R) -- (-0.2\R,-0.2\R);
		\draw[line width = 1pt,-round cap] (0,0.4\R) -- (0.2\R,-0.2\R);
		\draw[line width = 1pt] (-0.2\R,-0.2\R) -- (0.133\R,0);
		\draw[line width = 1pt] (0.2\R,-0.2\R) -- (-0.133\R,0);
		\draw[line width = 1pt,-round cap] (-0.133\R,0) -- (0.067\R,0.2\R);
		\draw[line width = 1pt,-round cap] (0.133\R,0) -- (-0.067\R,0.2\R);
		\draw[line width = 1pt,-round cap] (-0.213\R,0.4\R) -- (0.213\R,0.4\R);
		\draw[line width = 1pt,-round cap] \foreach \x in {-0.21, -0.14,...,0.22} {(\x\R,0.4\R) -- (\x\R,0.47\R)};
		\node (dim) at (0,0)  [align=center,minimum width=0.5\R,minimum height=1\R] {};
	},
}

\begin{tikzpicture}[
    ap/.style={draw, fill=gray!20, minimum width=0.5cm, minimum height=1.4cm},
    rep/.style={draw, circle, fill=blue!15, minimum size=0.5cm, inner sep=1pt},
    tgt/.style={draw, star, star points=5, fill=red!40, minimum size=0.5cm},
    obst/.style={draw, fill=gray!60, pattern=north east lines, pattern color=gray},
    hlink/.style={-{Latex[length=2mm]}, thick, blue!70!black},
    blink/.style={<->, thick, dashed, gray!70!black},
    hrlink/.style={-{Latex[length=2mm]}, thick, orange!80!black},
    rxlink/.style={-{Latex[length=2mm]}, thick, red!70!black},
    blocked/.style={dashed, thick, gray!60},
    font=\footnotesize
]
 
\newdimen\R
\R=2cm

\coordinate (TX) at (0,0);
\draw (TX) pic {bs};
\node[above=1cm of TX] {Tx AP};
\node[below=12pt of TX] {$\mathbf{w}$};
 
\node[obst, minimum width=0.6cm, minimum height=2.4cm] (OBS) at (4.2,0) {};
\node[below=1pt of OBS] {obstacle};
 
\draw[blocked] (TX) -- (8.8,0);
 
\node[rep] (R0) at (3,2.3)  {$0$};
\node[rep] (R1) at (4.5,2.3) {$1$};
\node[rep] (R2) at (6,2.3)  {$2$};
\node[rep] (R3) at (7.5,2.3) {$3$};
\node[above=2pt of R1, xshift=0.75cm] {repeaters deployed in ULA with distance $d$};
 
\node[tgt] (T) at (8.8,0) {};
\node[above=2pt of T] {target};
 
\coordinate (RX) at (8.8,-3);
\draw (RX) pic {bs};
\node[below=15pt of RX] {Rx AP (sensing)};
 
\draw[hlink] (TX) -- (R0) node[midway, above, sloped] {$h_0\mathbf{a}(\theta_0)$};
\draw[hlink] (TX) -- (R1);
\draw[hlink] (TX) -- (R2);
\draw[hlink] (TX) -- (R3) node[pos=0.40, below, sloped] {$h_3\mathbf{a}(\theta_3)$};
 
\draw[blink] (R0) -- (R1) node[midway, above] {$b_{0,1}$};
\draw[blink] (R1) -- (R2) node[midway, above] {$b_{1,2}$};
\draw[blink] (R2) -- (R3) node[midway, above] {$b_{2,3}$};
 

\draw[hrlink] (R0) -- (T); 
\draw[hrlink] (R1) -- (T); 
\draw[hrlink] (R2) -- (T); 
\draw[hrlink] (R3) -- (T); 

\coordinate (H0) at ($(R0)!0.50!(T)$); 
\coordinate (H1) at ($(R1)!0.50!(T)$); 
\coordinate (H2) at ($(R2)!0.50!(T)$); 
\coordinate (H3) at ($(R3)!0.50!(T)$); 

\node[draw=orange!80!black, dashed, ellipse, fit=(H0)(H1)(H2)(H3), inner sep=5pt ] (Hgroup) {}; 
\node[right=8mm of Hgroup] (Hlabel) {\color{orange!80!black}$\mathbf{q}$}; 
\draw[orange!80!black, thick] (Hgroup.east) -- (Hlabel.west);
 
\draw[rxlink] (T) -- ($(RX) + (0, 1cm)$) node[pos=0.1, left=2pt] {$\sigma$};
 
\end{tikzpicture}}
    \caption{System model. Tx AP illuminates a repeater cluster deployed in a ULA to illuminate a target in a NLOS region. A separate Rx AP receives the target echo with LOS.}
    \label{fig:system_model}
\end{figure}

We consider the system illustrated in \autoref{fig:system_model}, consisting of one transmitting AP and one receiving AP, both equipped with $M$ antennas. A radar target with radar cross-section (RCS) $\sigma_\mathrm{RCS}$ has LOS to the receiving AP, while the link to the transmitting AP is blocked. A swarm of $R$ repeaters with LOS to both the transmitting AP and the target is deployed to enable illumination and detection of the target. The positions of network nodes and the radar target are known to the network.

The transmitting AP transmits
\begin{equation}
    \mathbf{x}(t) = \mathbf{w}s(t),
\end{equation}
where $\mathbf{w} \in \mathbb{C}^M$ is the precoder, and $s(t)\in \mathbb{C}$ is a narrowband single-carrier waveform which satisfies $\mathbb{E}\!\left\{|s(t)|^2\right\} = 1$.
We have a swarm of $R$ repeaters where every repeater $l$ receives 
\begin{equation}\label{eq:receive-orig-model}
    u_l(t) = h_l\mathbf{a}(\theta_l)^{\mathrm{H}}\mathbf{x}(t) + \sum\limits_{r=1}^{R}b_{l,r}v_r(t) + n_l(t) + z_l(t),
\end{equation}
and transmits
\begin{equation}\label{eq:transmit-orig-model}
    v_l(t) = \alpha_l u_l(t),
\end{equation}
which captures the assumed non-negligible repeater-repeater interactions. The models in \eqref{eq:receive-orig-model} and \eqref{eq:transmit-orig-model} include:
    \begin{itemize}
        \item  $h_l$ is the LOS channel between the transmitter and repeater $l$, based on Friis free-space propagation formula for isotropic antennas
        \begin{equation*}
            h_l = \frac{\lambda}{4\pi d_l(\mathbf{p}_{\mathrm{AP}})}e^{j2\pi \frac{d_l(\mathbf{p}_{\mathrm{AP}})}{\lambda}}.
        \end{equation*}
        \item $d_l(\mathbf{p}_{\mathrm{AP}})$ is the Euclidean distance between repeater $l$ and the AP position $\mathbf{p}_{\mathrm{AP}}$.
        \item $\lambda$ is the wavelength of the carrier.
        \item $\mathbf{a}(\theta_l)$ is a steering vector with angle from transmitting AP to the repeater $\theta_l$.
        \item $b_{l,r}$ is the channel gain between repeater $l$ and $r$, it is 0 for $l=r$, i.e. no self interference.
        \item $\alpha_r$ is the complex repeater gain for repeater $r$.
        \item $n_l(t)$ is the AWGN that enters at repeater $l$.
        \item $z_l(t)$ is the clutter received at repeater $l$.
    \end{itemize}
For notational convenience, the channel and steering vectors are defined such that their Hermitian transposes represent the corresponding transmit-to-receive mappings. Additionally, the total symbol time $T_s$ is assumed to be much larger than the maximum delay $\tau_{\max}$, i.e. $T_s \gg \tau_{\max}$, where $\tau_{\max}$ is composed of the furthest propagation delay of the network, plus the largest repeater processing delay.

We define the stacked received and transmitted signal for all repeaters as $\mathbf{u}(t)=\left[u_1(t),u_2(t),\dots,u_R(t)\right]^{\mathrm{T}}$, and $\mathbf{v}(t) = \mathbf{D}(\boldsymbol{\alpha})\mathbf{u}(t)$, respectively, with $\boldsymbol{\alpha} = \left[\alpha_1, \alpha_2,\dots,\alpha_R\right]^{\mathrm{T}}$ and $\mathbf{D}(\boldsymbol{\alpha}) = \operatorname{diag}(\boldsymbol{\alpha})$. Hence, the received model is rewritten as
\begin{equation}
    \mathbf{u}(t) = \mathbf{A}\mathbf{x}(t) + \mathbf{B}\mathbf{v}(t) + \mathbf{n}(t) + \mathbf{z}(t),
\end{equation}
where $\mathbf{A}\in\mathbb{C}^{R\times M}$ has rows $h_l\mathbf{a}(\theta_l)^{\mathrm{H}}$, for $l=1,2,\dots,R$. $\mathbf{B}\in\mathbb{C}^{R\times R}$ contains the gains from the repeater-repeater interactions: $\left[\mathbf{B}\right]_{l,r}=b_{l,r}$ for $l,r = 1,2,\dots,R$. Note that as a consequence of the assumption of no self-interference of the repeaters, $\mathbf{B}$ has $0$'s on its diagonal. The AWGN and clutter at each repeater is stacked in $\mathbf{n}(t)$ and $\mathbf{z}(t)$, respectively. Substituting $\mathbf{v}(t)$ and $\mathbf{x}(t)$ in the signal models, as well as defining $\mathbf{F}(\boldsymbol{\alpha}) = \left(\mathbf{I}-\mathbf{B}\mathbf{D}(\boldsymbol{\alpha})\right)^{-1}$ we obtain 
\begin{equation}
    \mathbf{u}(t) = \mathbf{F}(\boldsymbol{\alpha})\left(\mathbf{A}\mathbf{w}s(t) + \mathbf{n}(t) + \mathbf{z}(t)\right),
\end{equation}
and
\begin{equation}
    \mathbf{v}(t) = \mathbf{D}(\boldsymbol{\alpha})\mathbf{u}(t) = \mathbf{D}(\boldsymbol{\alpha})\mathbf{F}(\boldsymbol{\alpha})\left(\mathbf{A}\mathbf{w}s(t) + \mathbf{n}(t) + \mathbf{z}(t)\right).
\end{equation}

The LOS channel between the repeater swarm and the sensing target is denoted by $q_l$ for each repeater $l$, and is defined as
\begin{equation}
    q_l = \dfrac{\lambda}{4\pi d_l(\mathbf{p}_\mathrm{t})}e^{j2\pi \frac{d_l(\mathbf{p}_\mathrm{t})}{\lambda}},
\end{equation}
for target position $\mathbf{p}_\mathrm{t}$, which we stack in a vector $\mathbf{q} = \left[q_1,q_2,\dots,q_R\right]^\mathrm{T}$. 
Finally, the signal arriving at the sensing target is given by
\begin{equation}\label{eq:target-receive}
\begin{split}
    y(t) &= \mathbf{q}^{\text{H}}\mathbf{D}(\boldsymbol{\alpha})\mathbf{F}(\boldsymbol{\alpha})\mathbf{A}\mathbf{w}s(t) \\
         &+ \mathbf{q}^{\text{H}}\mathbf{D}(\boldsymbol{\alpha})\mathbf{F}(\boldsymbol{\alpha})\mathbf{n}(t) \\
         &+ \mathbf{q}^{\text{H}}\mathbf{D}(\boldsymbol{\alpha})\mathbf{F}(\boldsymbol{\alpha})\mathbf{z}(t).
\end{split}
\end{equation}
The echo that is received at the receiving AP is 
\begin{equation}
    \mathbf{r}(t) = \sigma \mathbf{a}(\theta_t)y(t) + \mathbf{n}_r(t),
\end{equation}
where $\sigma$ denotes the effective target response, incorporating the target RCS and the LOS propagation attenuation and phase between the target and receiving AP. Also, $\theta_t$ is the angle between the target and the receiver, and $\mathbf{n}_r(t)$ is receiver AWGN. If we then consider a receive combiner of $\frac{1}{M}\mathbf{a}(\theta_t)^{\mathrm{H}}$, the received echo is expressed as
\begin{equation}\label{eq:final-echo}
    r(t) = \sigma y(t) + n_r(t).
\end{equation}

\section{Joint optimization of precoder and repeater gains}
To jointly determine the precoders and repeater gains, we formulate an optimization problem to maximize the received SNR at the receiving AP. However, to guarantee that the expressions are tractable, $\mathbf{F}(\boldsymbol{\alpha}) = \left(\mathbf{I}-\mathbf{B}\mathbf{D}(\boldsymbol{\alpha})\right)^{-1}$ must exist. For that reason, $\rho\left(\mathbf{B}\mathbf{D}(\boldsymbol{\alpha})\right)< 1$ is imposed where $\rho$ denotes the spectral radius, and thus we can write $\mathbf{F}(\boldsymbol{\alpha})$ as a Neumann series
\begin{equation}
    \mathbf{F}(\boldsymbol{\alpha})= (\mathbf{I}-\mathbf{B}\mathbf{D}(\boldsymbol{\alpha}))^{-1} = \sum\limits_{k=0}^\infty (\mathbf{B}\mathbf{D}(\boldsymbol{\alpha}))^k.
\end{equation}
This also gives an intuition of inter-repeater interactions where each term of the sum is one additional pass through the repeaters' amplifications. For example, the first term of the sum represents the repeaters' direct transmission of what is received from the transmitting AP, while subsequent terms are circulations of different order through the repeater swarm.

To determine the SNR expression, from \eqref{eq:target-receive} and \eqref{eq:final-echo} our useful signal is $\sigma\mathbf{q}^{\mathrm{H}}\mathbf{D}(\boldsymbol{\alpha})\mathbf{F}(\boldsymbol{\alpha})\mathbf{A}\mathbf{w}s(t)$ and noise terms $$\sigma\mathbf{q}^{\mathrm{H}}\mathbf{D}(\boldsymbol{\alpha})\mathbf{F}(\boldsymbol{\alpha})\mathbf{n}(t) + \sigma\mathbf{q}^{\mathrm{H}}\mathbf{D}(\boldsymbol{\alpha})\mathbf{F}(\boldsymbol{\alpha})\mathbf{z}(t) + n_r(t).$$ To collect everything dependent on $\boldsymbol{\alpha}$, let $\mathbf{K}(\boldsymbol{\alpha})=\mathbf{D}(\boldsymbol{\alpha})\mathbf{F}(\boldsymbol{\alpha})$.
Thus, assuming the different noise sources and the clutter are uncorrelated, the SNR is
\begin{equation}\label{eq:SNR-expr}
    \gamma(\mathbf{w}, \boldsymbol{\alpha}) = \dfrac{|\sigma|^2 |\mathbf{q}^{\mathrm{H}}\mathbf{K}(\boldsymbol{\alpha})\mathbf{A}\mathbf{w}|^2}{|\sigma|^2 \mathbf{q}^{\mathrm{H}}\mathbf{K}(\boldsymbol{\alpha})\left(\mathbf{R}_n + \mathbf{R}_z\right)\mathbf{K}(\boldsymbol{\alpha})^{\mathrm{H}}\mathbf{q} + \sigma_r^2}.
\end{equation}
$\mathbf{R}_n$, $\mathbf{R}_z$, and $\sigma_r^2$ are the repeater noise covariance, clutter covariance, and receiver AP noise variance, respectively. The following optimization problem is proposed 
\begin{subequations}\label{eq:orig-optimization}
\begin{align}
    \max_{\mathbf{w}, \boldsymbol{\alpha}} \quad &\gamma(\mathbf{w}, \boldsymbol{\alpha}) \\
    \text{s.t.} \quad & ||\mathbf{w}||^2_2 \leq P_\mathrm{Tx}\\
    & 0 \leq|\alpha_r| \leq \alpha_{\mathrm{max}} \quad \forall r \label{eq:gain-constraint} \\
    & ||\mathbf{B}\mathbf{D}(\boldsymbol{\alpha})||_2 \leq 1 - \epsilon\quad \label{eq:stability-constraint}\\
    & \mathbb{E}\!\left\{|v_r|^2\right\} \leq P_R \quad \forall r
\end{align}
\end{subequations}
where we maximize the received SNR w.r.t. the transmit precoder and repeater gains, with a transmit AP maximum output power $P_\mathrm{Tx}$, a maximum repeater gain $\alpha_{\mathrm{max}}$ for all repeaters, and a maximum output power for each repeater $P_R$. The stability constraint on the spectral radius of $\mathbf{B}\mathbf{D}(\boldsymbol{\alpha})$ is changed since $\rho\left(\mathbf{B}\mathbf{D}(\boldsymbol{\alpha})\right) \leq ||\mathbf{B}\mathbf{D}(\boldsymbol{\alpha})||_2$, and thus the constraint is conservatively replaced by $||\mathbf{B}\mathbf{D}(\boldsymbol{\alpha})||_2\leq 1 - \epsilon$, for some $\epsilon > 0$. This optimization is non-convex so alternating optimization (AO) is employed to facilitate solving the problem efficiently.

\subsection{Precoders}
The first AO step is solving \eqref{eq:orig-optimization} w.r.t. the transmit precoder $\mathbf{w}$. Only the numerator of \eqref{eq:SNR-expr} depends on $\mathbf{w}$, and conversely, constraint \eqref{eq:gain-constraint} and \eqref{eq:stability-constraint} do not vary with $\mathbf{w}$ and can be ignored. Let $\mathbf{e}_r$ be a standard unit vector with only a $1$ in position $r$ and 
\begin{equation}
    \mathbf{c}_1(\boldsymbol{\alpha}) = \left(\mathbf{q}^{\mathrm{H}}\mathbf{K}(\boldsymbol{\alpha})\mathbf{A}\right)^{\mathrm{H}},
\end{equation}
\begin{equation}
    \mathbf{c}_r(\boldsymbol{\alpha}) = \left(\mathbf{e}_r^{\mathrm{H}}\mathbf{K}(\boldsymbol{\alpha})\mathbf{A}\right)^{\mathrm{H}}.
\end{equation}
Because $\mathbf{w}$ only enters through absolute values in \eqref{eq:orig-optimization}, the problem is invariant to a common phase rotation in $\mathbf{w}$. Following the reformulation in \cite{bengtsson_optimal_nodate}, we obtain the equivalent optimization problem
\begin{subequations}
\begin{align}
    \max_{\mathbf{w}} \quad &\Re\left\{\mathbf{c}_1^{\mathrm{H}}\mathbf{w}\right\}\\
    \text{s.t.} \quad & ||\mathbf{w}||_2 \leq \sqrt{P_\mathrm{Tx}}\\
    & |\mathbf{c}_r^{\mathrm{H}}\mathbf{w}|^2 + \mathbf{e}_r^{\mathrm{H}}\mathbf{K}(\boldsymbol{\alpha})(\mathbf{R}_n + \mathbf{R}_z)\mathbf{K}(\boldsymbol{\alpha})^\mathrm{H}\mathbf{e}_r \leq P_R \quad \forall r \\
    & \Re\left\{\mathbf{c}_1^{\mathrm{H}}\mathbf{w}\right\} \geq 0 \\
    & \Im\left\{\mathbf{c}_1^{\mathrm{H}}\mathbf{w}\right\} = 0
\end{align}
\end{subequations}

\subsection{Repeater Gains}
The second AO step optimizes the complex repeater gains $\boldsymbol{\alpha}$, which appear in both the numerator and denominator, making this step more cumbersome to handle. Similarly to the $\mathbf{w}$ AO step, the $\boldsymbol{\alpha}$ independent transmit AP power constraint is ignored.

To begin our reworking of the objective function we employ successive convex approximation (SCA) to iteratively solve convex subproblems that approximate the original problem. In this case it means successively linearizing $\mathbf{K}(\boldsymbol{\alpha})$ around the previous SCA iteration's optimal result $\boldsymbol{\alpha}_k$. The first-order Taylor approximation of $\mathbf{K}(\boldsymbol{\alpha})$ around $\boldsymbol{\alpha}_k$ is given by 
\begin{equation}
    \hat{\mathbf{K}}_k(\boldsymbol{\alpha}) = \mathbf{K}_k + \sum\limits_{r=1}^{R}\mathbf{K}'_{k, r}\left(\alpha_r - \alpha_{k,r}\right)
\end{equation}
where subscript $k$ without an argument denotes a matrix being evaluated at $\boldsymbol{\alpha}_k$, and
\begin{equation}
    \mathbf{K}'_{k, r} = \dfrac{\partial\mathbf{K}(\boldsymbol{\alpha}_k)}{\partial{\alpha_r}} = \mathbf{E}_r\mathbf{F}_k + \mathbf{D}_k\mathbf{F}_k\mathbf{B}\mathbf{E}_r\mathbf{F}_k,
\end{equation}
with $\mathbf{E}_r = \operatorname{diag}(\mathbf{e}_r)$. To ensure our optimal value for $\boldsymbol{\alpha}$ does not stray too far from the point of linearization, a trust region constraint is added: $||\boldsymbol{\alpha} - \boldsymbol{\alpha}_k|| \leq \Delta_K$, where $\Delta_K$ is the threshold for how far away from $\boldsymbol{\alpha}_k$ we can operate \cite{martins_deep_2026}.

Still, the objective function is comprised of a quotient between two now convex/concave functions. Thus, following \cite{shen_fractional_2018}, a quadratic transform is applied by first defining
\begin{equation}
    A_k(\boldsymbol{\alpha}) = \sigma\mathbf{q}^{\mathrm{H}}\hat{\mathbf{K}}_k(\boldsymbol{\alpha})\mathbf{A}\mathbf{w},
\end{equation}
and
\begin{equation}
    B_k(\boldsymbol{\alpha}) = |\sigma|^2\mathbf{q}^{\mathrm{H}}\hat{\mathbf{K}}_k(\boldsymbol{\alpha})(\mathbf{R}_n + \mathbf{R}_z)\hat{\mathbf{K}}_k(\boldsymbol{\alpha})^{\mathrm{H}}\mathbf{q} + \sigma_r^2.
\end{equation}
Then, the resulting convex problem is 
\begin{subequations}
\begin{align}
    \max_{\boldsymbol{\alpha}} \quad &2\Re\left\{\kappa_k^*A_k(\boldsymbol{\alpha})\right\} - |\kappa_k|^2B_k(\boldsymbol{\alpha})\\
    \text{s.t.} \quad & 0 \leq|\mathbf{e}_r^{\mathrm{H}}\mathbf{D}(\boldsymbol{\alpha})\mathbf{e}_r| \leq \alpha_{\mathrm{max}} \quad \forall r \\
    & ||\mathbf{B}\mathbf{D}(\boldsymbol{\alpha})||_2 \leq 1 - \epsilon\\
    \begin{split}
        &|\mathbf{e}_r^{\mathrm{H}}\hat{\mathbf{K}}_k(\boldsymbol{\alpha})\mathbf{A}\mathbf{w}|^2 \\
        &\quad+ \mathbf{e}_r^{\mathrm{H}}\hat{\mathbf{K}}_k(\boldsymbol{\alpha})(\mathbf{R}_n + \mathbf{R}_z)\hat{\mathbf{K}}_k(\boldsymbol{\alpha})^{\mathrm{H}}\mathbf{e}_r\leq P_R \quad \forall r
    \end{split} \\
    & ||\boldsymbol{\alpha} - \boldsymbol{\alpha}_k|| \leq \Delta_K
\end{align}
\end{subequations}
where $\kappa_k$ is the quotient $\frac{A_k(\boldsymbol{\alpha})}{B_k(\boldsymbol{\alpha})}$ evaluated in $\boldsymbol{\alpha}_k$ for SCA iteration $k+1$.

\section{Results}
The proposed joint precoder and repeater gain design is evaluated through simulations for the specified network layouts. For this, the covariances for the repeater noise and clutter are chosen as $\mathbf{R}_n + \mathbf{R}_z =\sigma_{n+z}^2\mathbf{I}_R$. The simulation parameters are summarized in \autoref{tab:params}.
\begin{table}[!t]
  \centering
  \caption{Simulation Parameters}
  \label{tab:params}
  \begin{tabular}{lc}
    \toprule
    Parameter & Value \\
    \midrule
    Carrier frequency & $3.5$~GHz \\
    $\sigma_{n+z}^2$, $\sigma_r^2$ & $-100$~dBm \\
    Target RCS & $10$~m$^2$ \\
    $M$ & $16$ \\
    $P_{\mathrm{Tx}}$ & $40$~dBm \\
    $P_R$ & $20$~dBm \\
    $\alpha_{\max}$ & $30$~dB \\
    Tx AP position & $(0,0)$~m \\
    Rx AP position & $(30,-15)$~m \\ 
    Nominal target position & $(30,0)$~m \\
    Repeater deployment center & $(15,0)$~m \\
    Min.\ repeater spacing & $4$~m \\
    $\epsilon$ & $0.05$ \\
    $\Delta_K$ & $10$ \\
    AO convergence threshold & $10^{-2}$ \\
    SCA convergence threshold & $10^{-2}$ \\
    Max. AO iterations & $10$ \\
    Max. SCA iterations & $20$ \\
    $P_{FA}$ & $10^{-4}$ \\
    \bottomrule
  \end{tabular}
\end{table}

Two repeater swarm topologies are compared: a ULA and a circular deployment. For the ULA, one repeater is placed at the defined swarm center, with additional repeaters placed alternately on either side at a spacing of $4$~m, forming a vertical array. The circular deployment places repeaters evenly on a circle with the same center point as for the ULA and of a fixed radius such that the repeaters will have $4$~m minimum spacing at the maximum number of repeaters for that trial. Furthermore, the joint optimization procedure is compared against \textit{MRT-only} which optimizes the transmit precoder $\mathbf{w}$, but keeps the repeater gains fixed at $\alpha_r = \alpha_{\max}$.

\subsection{Probability of detection}
The SNR can also be translated into probability of detection of the target $P_\mathrm{D}$, given a probability of false-alarm $P_\mathrm{FA}$, and number of noncoherently integrated pulses $N$, as
\begin{equation}
    P_\mathrm{D} = \left(1+ \exp\left\{-\frac{\left(\sqrt{N}\gamma(\mathbf{w}, \boldsymbol{\alpha})\right)^{\frac{10}{C}}-A}{0.12A + 1.7}\right\}\right)^{-1},
\end{equation}
\begin{equation}
    A = \ln\left(\frac{0.62}{P_{\mathrm{FA}}}\right),
\end{equation}
and 
\begin{equation}
    C=\left(6.2+\frac{4.54}{\sqrt{N+0.44}}\right).
\end{equation}
This follows from a rewriting of Albersheim's equation \cite[p. 567]{richards_principles_2010}. Previously, only one pulse/symbol spanning $T_s$ seconds has been considered, whereas the expression above allows us to investigate how integrating multiple such pulses affects the sensing performance.

\subsection{Numerical Results}
\begin{figure}[t]
    \centering
    \includegraphics[width=\columnwidth]{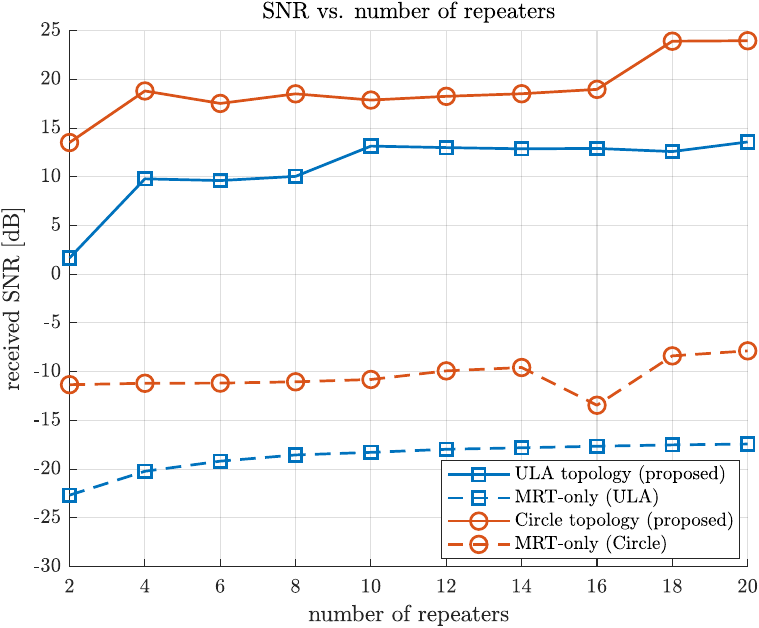}
    \caption{Received SNR versus number of repeaters for both ULA and circle topologies, proposed scheme vs. MRT-only baseline.}
    \label{fig:repeaters-vs-SNR}
\end{figure}
\autoref{fig:repeaters-vs-SNR} displays the SNR as a function of the number of repeaters. For both topologies, the proposed joint optimization consistently outperforms the fixed-gain baseline. This illustrates the benefit of jointly controlling the repeaters' amplification and phase, which allows the inter-repeater interactions to be exploited while limiting detrimental amplification of interference and noise. The circular deployment also achieves a higher SNR than the ULA for the considered geometry. This difference can be attributed to the different repeater-to-target and inter-repeater geometries. However, a more detailed analysis is required to isolate the dominant geometric effect.

\begin{figure}[t]
    \centering
    \includegraphics[width=\columnwidth]{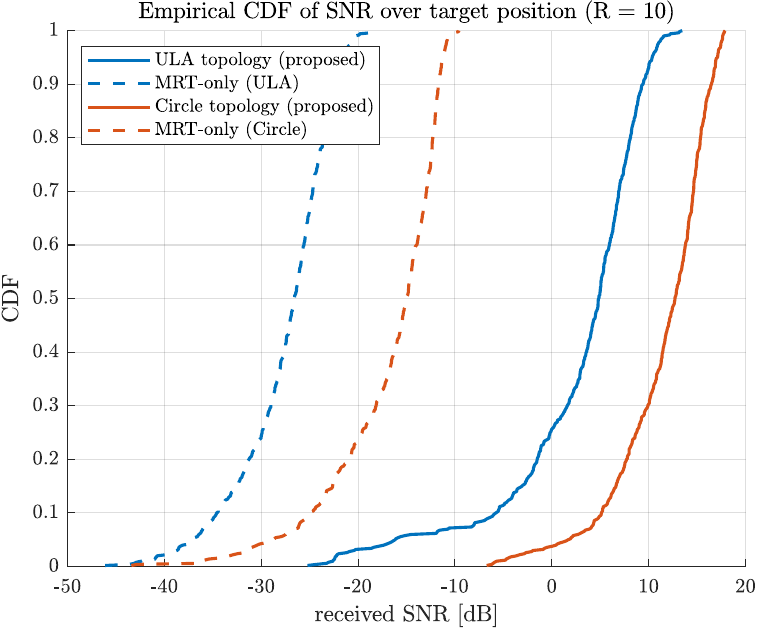}
    \caption{Empirical CDF of received SNR over target position (varying in a line of $5$~m), for both ULA and circle topologies, proposed scheme vs. MRT-only baseline.}
    \label{fig:SNR-vs-pos}
\end{figure}
To investigate the system's sensitivity to target position mismatch, \autoref{fig:SNR-vs-pos} shows the empirical CDF of the received SNR as the target position is varied after optimization for the nominal position, i.e., the $y$-axis gives the fraction of evaluated target positions for which the received SNR is less than or equal to the corresponding value on the $x$-axis. The target is moved along a $5$-m line while the precoder and repeater gains remain fixed at the values optimized for the nominal target position. As previously observed, the SNR gaps between the fixed-gain baseline and the proposed ULA and circular deployments remain relatively unchanged. More interestingly, the similar steepness of the curves indicates comparable sensitivity to target-position mismatch, except for the proposed ULA deployment, which exhibits a larger degradation. This may result from the more spatially varying interference and illumination pattern of the ULA, although a full characterization of this behavior is left for future work.

\begin{figure}[t]
    \centering
    \includegraphics[width=\columnwidth]{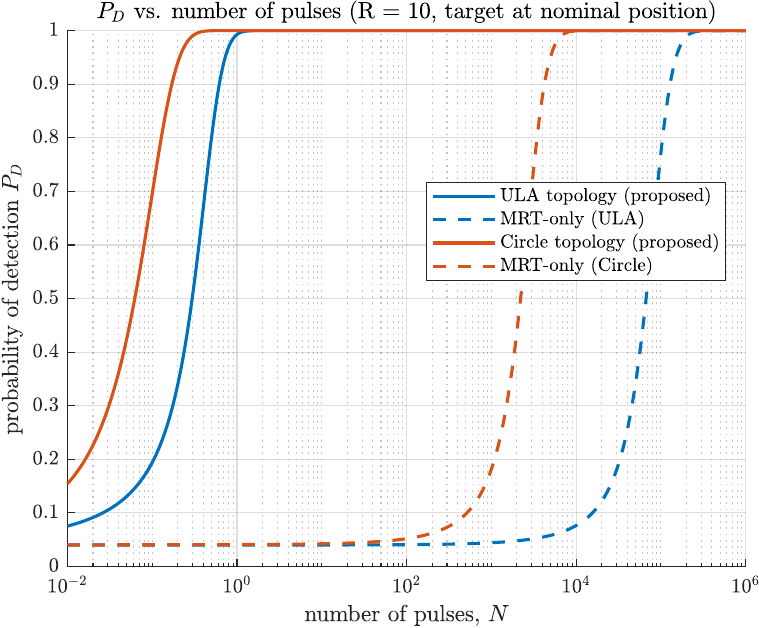}
    \caption{Probability of detection versus number of pulses $N$, for both ULA and circle topologies, proposed scheme vs. MRT-only baseline.}
    \label{fig:pd-vs-N}
\end{figure}
Finally, \autoref{fig:pd-vs-N} demonstrates the probability of target detection given the number of noncoherently integrated pulses. Although a fractional number of pulses is not physically meaningful, it is included in the plot to better illustrate the trends. Given the relatively high received SNR values for the considered system geometry, a single pulse is sufficient to achieve a high detection probability for both the ULA and circular deployments under the proposed scheme. In contrast, the fixed-gain baseline requires hundreds to thousands of pulses to achieve comparable detection probabilities. Furthermore, the performance gap between the ULA and circular topologies is reduced under the proposed optimization, indicating that optimizing the repeater gains can partially compensate for differences in deployment geometry.

\section{Conclusions}
This paper investigated repeater-assisted bistatic sensing where the direct link between transmitter and target is blocked. A general model for a swarm of mutually interacting repeaters was considered and a joint precoder and repeater-gain optimization was proposed to maximize the received SNR at the sensing receiver, while maintaining power and stability constraints. Numerical results demonstrate that the proposed joint optimization outperforms fixed-gain repeaters for the considered deployments. Furthermore, the results show that the repeater deployment geometry affects the achievable sensing performance, with the circular deployment surpassing the ULA deployment for the considered system. Future work includes further investigation of geometric effects and inter-repeater interactions as well as extending the comparisons to more repeater deployment topologies. 

\printbibliography

@article{martins_deep_2026,
	title = {Deep Unfolding-Based {SCA} for {ISAC} Non-Convex Precoding Design: Learning Adaptive Schedules},
	volume = {25},
	shorttitle = {Deep Unfolding-Based {SCA} for {ISAC} Non-Convex Precoding Design},
	pages = {23947--23962},
	journaltitle = {{IEEE} Transactions on Wireless Communications},
	author = {Martins, Rafael Marasca and Costa, Bruno Felipe and Mathias, Luis Carlos and Abrão, Taufik},
	date = {2026},
}

@article{shen_fractional_2018,
	title = {Fractional Programming for Communication Systems--Part {I}: Power Control and Beamforming},
	volume = {66},
	shorttitle = {Fractional Programming for Communication Systems--Part {I}},
	pages = {2616--2630},
	number = {10},
	journaltitle = {{IEEE} Transactions on Signal Processing},
	shortjournal = {{IEEE} Trans. Signal Process.},
	author = {Shen, Kaiming and Yu, Wei},
	date = {2018-05-15},
}

@article{talisa_benefits_2016,
	title = {Benefits of Digital Phased Array Radars},
	volume = {104},
	number = {3},
	journal = {Proceedings of the IEEE},
	author = {Talisa, Salvador H. and O'Haver, Kenneth W. and Comberiate, Thomas M. and Sharp, Matthew D. and Somerlock, Oscar F.},
	month = mar,
	year = {2016},
	pages = {530--543},
}

@inproceedings{ayoubi_network-controlled_2023,
	title = {Network-Controlled Repeaters vs. Reconfigurable Intelligent Surfaces for 6G {mmW} Coverage Extension: A Simulative Comparison},
	shorttitle = {Network-Controlled Repeaters vs. Reconfigurable Intelligent Surfaces for 6G {mmW} Coverage Extension},
	eventtitle = {21st Mediterranean Communication and Computer Networking Conference ({MedComNet})},
	pages = {196--202},
	booktitle = {21st Mediterranean Communication and Computer Networking Conference ({MedComNet})},
	author = {Ayoubi, Reza Aghazadeh and Mizmizi, Marouan and Tagliaferri, Dario and Donno, Danilo De and Spagnolini, Umberto},
	date = {2023-06},
}

@article{bjornson_intelligent_2020,
	title = {Intelligent Reflecting Surface Versus Decode-and-Forward: How Large Surfaces are Needed to Beat Relaying?},
	volume = {9},
	shorttitle = {Intelligent Reflecting Surface Versus Decode-and-Forward},
	pages = {244--248},
	number = {2},
	journaltitle = {{IEEE} Wireless Communications Letters},
	author = {Björnson, Emil and Özdogan, Özgecan and Larsson, Erik G.},
	date = {2020-02},
}

@inproceedings{abedini_smart_2024,
	title = {Smart and Green Networks Using Repeaters and Reconfigurable Intelligent Surfaces},
	eventtitle = {{IEEE} International Conference on Communications Workshops},
	pages = {1127--1133},
	booktitle = {{IEEE} International Conference on Communications Workshops},
	author = {Abedini, Navid and Luo, Tao},
	date = {2024-06},
}

@article{li_ris-based_2025,
	title = {{RIS}-Based Physical Layer Security for Integrated Sensing and Communication: A Comprehensive Survey},
	volume = {12},
	shorttitle = {{RIS}-Based Physical Layer Security for Integrated Sensing and Communication},
	pages = {32444--32468},
	number = {16},
	journaltitle = {{IEEE} Internet of Things Journal},
	author = {Li, Yongxiao and Khan, Feroz and Ahmed, Manzoor and Soofi, Aized Amin and Khan, Wali Ullah and Sheemar, Chandan Kumar and Asif, Muhammad and Han, Zhu},
	date = {2025-08},
}

@article{willhammar_achieving_2025,
	title = {Achieving Distributed {MIMO} Performance with Repeater-Assisted Cellular Massive {MIMO}},
	volume = {63},
	number = {3},
	journal = {IEEE Communications Magazine},
	author = {Willhammar, Sara and Iimori, Hiroki and Vieira, Joao and Sundström, Lars and Tufvesson, Fredrik and Larsson, Erik G.},
	month = mar,
	year = {2025},
	pages = {114--119},
}

@misc{osorio_physical-layer_2026,
	title = {Physical-Layer Aspects of Repeater-Assisted {MIMO}},
	number = {{arXiv}:2609.29846},
	publisher = {{arXiv}},
	author = {Osorio, Diana P. M. and Ueda, Kohei and Chowdhury, Anubhab and Iimori, Hiroki and Hama, Yuto and Ishibashi, Koji and Larsson, Erik G.},
	date = {2026-09-24},
	eprinttype = {arxiv},
	eprint = {2609.29846},
}

@misc{jopanya_enabling_2025,
	title = {Enabling Drone Detection with {SWARM} Repeater-Assisted {MIMO} {ISAC}},
	number = {{arXiv}:2509.19119},
	publisher = {{arXiv}},
	author = {Jopanya, Palatip and Osorio, Diana P. M.},
	date = {2026-08-31},
	eprinttype = {arxiv},
	eprint = {2509.19119},

}

@article{chowdhury_performance_2026,
	title = {On the Performance of Dual-Antenna Repeater-Assisted Bi-Static {MIMO} {ISAC}},
	volume = {15},
	pages = {2468--2472},
	journaltitle = {{IEEE} Wireless Communications Letters},
	author = {Chowdhury, Anubhab and Larsson, Erik G.},
	date = {2026},
}

@article{werbunat_multichannel_2024,
	title = {Multichannel Repeater for Coherent Radar Networks Enabling High-Resolution Radar Imaging},
	volume = {72},
	pages = {3247--3259},
	number = {5},
	journaltitle = {{IEEE} Transactions on Microwave Theory and Techniques},
	author = {Werbunat, David and Woischneck, Benedikt and Lerch, Julian and Schweizer, Benedikt and Michev, Rossen and Bonfert, Christina and Hasch, Jürgen and Waldschmidt, Christian},
	date = {2024-05},
}

@article{bai_repeater_2026,
	title = {Repeater Swarm-Assisted Cellular Systems: Interaction Stability and Performance Analysis},
	volume = {25},
	shorttitle = {Repeater {Swarm}-{Assisted} {Cellular} {Systems}},
	journal = {IEEE Transactions on Wireless Communications},
	author = {Bai, Jianan and Chowdhury, Anubhab and Hansson, Anders and Larsson, Erik G.},
	year = {2026},
	pages = {10018--10034},
}

@book{richards_principles_2010,
	address = {Raleigh (N.C.)},
    title = {Principles of Modern Radar: Basic Principles},
	publisher = {SciTech publ},
	editors = {Richards, Mark A. and Scheer, James A. and Holm, William A.},
	year = {2010},
}

@inproceedings{bengtsson_optimal_nodate,
	author = {Bengtsson, Mats and Ottersten, Björn},
	title = {Optimal Downlink Beamforming Using Semideﬁnite Optimization},
    year = {1999},
    pages = {987--996},
    eventtitle = {37th Annual Allerton Conference on Communication,Control, and Computing},
    booktitle = {37th Annual Allerton Conference on Communication,Control, and Computing},
}

\end{document}